%% file: sgd_flat_minima.tex
\documentclass[11pt]{article}
\usepackage[margin=0.9in]{geometry}
\usepackage{amsmath,amssymb,bm}
\usepackage{graphicx}
\usepackage{placeins}
\usepackage{tikz}
\usepackage[numbers,sort&compress]{natbib}
\usepackage[hidelinks]{hyperref}

\title{Why can SGD prefer flatter minima?\\A pedagogical toy model}
\author{Ilya Nemenman\\[2pt]
  \small Departments of Physics and Biology,\\
  \small Initiative in Theory and Modeling of Living Systems,\\
  \small Emory University, Atlanta, Georgia\\
  \small \href{mailto:ilya.nemenman@emory.edu}{\texttt{ilya.nemenman@emory.edu}}}
\date{}

\begin{document}
\maketitle

\begin{abstract}
This note gives simple examples of how stochastic gradient descent (SGD) can
favor flatter minima. In linear regression with noisy labels, the same
curvature that gives stronger restoring forces also gives larger random
kicks. The two effects nearly balance at small learning rates. At larger
learning rates the balance changes, and a second example shows how SGD can
leave a narrow ravine for a broader bowl of the same depth. I developed
these examples while teaching \emph{Physics and AI} at Emory University
and found them useful in class. I have not encountered this particular
pair of examples in other courses on the subject, so I share them here
for students and instructors.
\end{abstract}

\section{Gradient descent with random kicks}

Stochastic gradient descent (SGD) is widely believed to have an
``implicit regularization'' effect: the stochasticity can bias training
away from extremely sharp, isolated basins and can help the dynamics drift
through (and remain within) broader regions of low
loss~\cite{YangTangTu2023,WeiSchwab2019,ZhangEtAl2018,ZhuEtAl2019}. In neural-network experiments,
flatter solutions have been associated with better generalization, meaning
better performance on unseen data~\cite{KeskarEtAl2017}.
To see, in the cleanest possible setting, how the stochasticity of SGD
``talks to'' local geometry to achieve these outcomes, it is useful to work through a model where
every object can be written down explicitly.
We first use linear regression to calculate the fluctuations in a single
quadratic well, then use a two-minimum example to see how those fluctuations
can help SGD leave a narrow ravine.

We want to fit a model, parameterized by $\bm{\theta}$, to the data  by
minimizing a loss $\mathcal L(\bm{\theta})$. In gradient descent we move
opposite to the gradient,
\[
  \bm{\theta}_{t+1}=\bm{\theta}_t-\eta\nabla\mathcal L(\bm{\theta}_t),
\]
where $\eta>0$ is the step size, or learning rate. The loss is often an
empirical average over a large dataset (the full batch). For $N$ examples, the full-batch
loss is
\[
  \mathcal L_{\mathrm{train}}(\bm{\theta})
    =\frac{1}{N}\sum_{\mu=1}^N \ell_\mu(\bm{\theta}),
\]
where $\ell_\mu(\bm{\theta})$ is the loss on example $\mu$.
The formal gradient is therefore itself an average, so a single exact
gradient descent step requires touching all $N$ examples.

Looping over all examples for large $N$ is computationally costly, but there is a simple and very general workaround: we can replace that full
gradient by an estimate computed on a small random sample of data,
called a mini-batch. At step $t$, let
$\mathcal B_t=(\mu_{t,1},\ldots,\mu_{t,B})$ be the list of $B$ sampled
indices from $\{1,\ldots,N\}$. Define the mini-batch loss
\[
  \mathcal L_{\mathcal B_t}(\bm{\theta})
    =\frac{1}{B}\sum_{j=1}^{B}\ell_{\mu_{t,j}}(\bm{\theta}),
  \qquad
  \bm g_t\equiv\nabla\mathcal L_{\mathcal B_t}(\bm{\theta}_t).
\]
SGD is then simply gradient descent on the mini-batch objective:
\[
  \bm{\theta}_{t+1}=\bm{\theta}_t-\eta\bm g_t.
\]
Crucially, $\bm g_t$ is random because $\mathcal B_t$ is random.
If we draw each mini-batch uniformly from the dataset, independently of
the batches used in previous steps, then $\bm g_t$ is an unbiased estimate
of the full-batch gradient at fixed $\bm{\theta}_t$.

In the examples below we draw fresh independent examples from the
population at each step. The mini-batch gradient now estimates the
gradient of the population loss $\mathcal L$, which is the expected loss
on a fresh example. Writing
$\bm{\xi}_t=\bm g_t-\nabla\mathcal L(\bm{\theta}_t)$ for the gradient
noise, we can express the same update as
\begin{equation}
  \bm{\theta}_{t+1}
    =\bm{\theta}_t-\eta\nabla\mathcal L(\bm{\theta}_t)-\eta\bm{\xi}_t.
  \label{eq:sgd}
\end{equation}
The noise has zero mean at fixed $\bm{\theta}_t$. In SGD, we are
differentiating a different mini-batch objective at each step. The
randomness is not something we add on top of a fixed landscape. Instead,
it is the randomness of the landscape we are actually optimizing at
that step.

How does this noise change the behavior of the optimizer?
Does it help SGD escape narrow minima? To answer this question,
we need to understand how the size of the random kicks in different
directions, described by the gradient-noise covariance, is related to
the local curvature of the loss landscape.

\section{A toy model: SGD in linear regression with squared loss}

We consider linear regression in $d$ dimensions with squared loss.
An example consists of an input $\bm x_\mu\in\mathbb R^d$ and a label
$y_\mu$.
The labels are generated by a fixed rule, called the teacher model, of the form
\[
  y_\mu=\bm x_\mu^\top\bm{\theta}_*+\varepsilon_\mu,
  \qquad
  \mathbb E[\varepsilon_\mu]=0,\qquad
  \mathbb E[\varepsilon_\mu^2]=\sigma^2.
\]
where the label noise $\varepsilon_\mu$ is independent of the input.
At each SGD step, we draw one fresh example $(\bm x_\mu,y_\mu)$ from the
population.
The per-example loss is
\[
  \ell_\mu(\bm{\theta})=\tfrac12(\bm x_\mu^\top\bm{\theta}-y_\mu)^2,
\]
and the population objective is
$\mathcal L(\bm{\theta})=\mathbb E[\ell_\mu(\bm{\theta})]$.
A short calculation gives the per-example gradient
\[
  \nabla\ell_\mu(\bm{\theta})
  =\bm x_\mu(\bm x_\mu^\top\bm{\theta}-y_\mu)
  =\bm x_\mu\bm x_\mu^\top(\bm{\theta}-\bm{\theta}_*)
   -\varepsilon_\mu\bm x_\mu .
\]
The Hessian (the matrix of second derivatives) of the population loss is
\[
  \mathbf H=\nabla^2\mathcal L(\bm{\theta})
    =\mathbb E[\bm x_\mu\bm x_\mu^\top],
\]
and, crucially, it is independent of $\bm{\theta}$ in this model.
Since the label noise is independent of the input and has zero mean,
the population gradient is $\mathbf H(\bm{\theta}-\bm{\theta}_*)$.
It vanishes at $\bm{\theta}_*$, which therefore minimizes the
population loss. We take $\mathbf H$ to be positive definite so that
every mode has positive curvature.

Exactly at $\bm{\theta}=\bm{\theta}_*$, the per-example gradient becomes
$\nabla\ell_\mu(\bm{\theta}_*)=-\varepsilon_\mu\bm x_\mu$.
Then, for single-example SGD ($B=1$), the gradient-noise covariance at
the optimum is
\[
  \operatorname{Cov}\bigl(\nabla\ell_\mu(\bm{\theta}_*)\bigr)
  =\mathbb E[\varepsilon_\mu^2]\,\mathbb E[\bm x_\mu\bm x_\mu^\top]
  =\sigma^2\mathbf H .
\]
Now let each mini-batch contain $B$ fresh independent examples from the
population. Since the mini-batch gradient averages $B$ independent
single-example gradients, at the optimum we have
\begin{equation}
  \operatorname{Cov}(\bm{\xi}_t\mid\bm{\theta}_t=\bm{\theta}_*)
    =\frac{1}{B}\operatorname{Cov}\bigl(\nabla\ell_\mu(\bm{\theta}_*)\bigr)
    =\frac{\sigma^2}{B}\mathbf H .
  \label{eq:kick}
\end{equation}

To make the geometric structure of the problem more explicit, diagonalize
the Hessian in an orthonormal eigenbasis, $\mathbf H\bm v_k=\lambda_k\bm v_k$.
A displacement $u\bm v_k$ from the minimum increases the loss by
$\lambda_k u^2/2$. Thus larger eigenvalues $\lambda_k$ correspond to
sharper (stiffer) directions.
In this eigenbasis, \eqref{eq:kick} says that the noise variance
along mode $\bm v_k$ is $\sigma^2\lambda_k/B$.
That is, in this toy problem, the stochastic gradient noise is
\emph{curvature-scaled}: sharper directions (larger $\lambda_k$) receive
larger instantaneous gradient fluctuations. Thus, for a single SGD step
starting at $\bm{\theta}_*$, the variance of the random kick
$-\eta\bm{\xi}_t$ along $\bm v_k$ is $\eta^2\sigma^2\lambda_k/B$.

\section{From one step to stationary fluctuations}

This conclusion is about the increment noise.
What about the long-time fluctuations of the SGD iteration itself, once we
account for deterministic contraction by the loss landscape?
The gradient-noise covariance in \eqref{eq:kick} is exact at $\bm{\theta}_*$.
Away from this point, the term
$\bm x_\mu\bm x_\mu^\top(\bm{\theta}-\bm{\theta}_*)$ in the per-example
gradient also fluctuates. For inputs with finite fourth moments, it
contributes an additional term to the noise covariance that is quadratic
in the displacement from $\bm{\theta}_*$ (the cross term vanishes by
independence and the zero mean of the label noise).
To analyze fluctuations near $\bm{\theta}_*$, we approximate the
gradient-noise covariance by its value at $\bm{\theta}_*$.
We can implement this approximation by evaluating the gradient noise at
$\bm{\theta}_*$ on each fresh batch while keeping the exact population
gradient at $\bm{\theta}_t$. Write
$\bm{\delta}_t=\bm{\theta}_t-\bm{\theta}_*$,
$\delta_t^{(k)}=\bm v_k^\top\bm{\delta}_t$, and let
$\xi_t^{(k)}$ denote the resulting noise along $\bm v_k$.
Projecting \eqref{eq:sgd} onto an eigenmode $\bm v_k$ yields the
one-dimensional recursion
\begin{equation}
  \delta_{t+1}^{(k)}
    =(1-\eta\lambda_k)\delta_t^{(k)}-\eta\xi_t^{(k)},
  \qquad
  \operatorname{Var}(\xi_t^{(k)})=\frac{\sigma^2}{B}\lambda_k .
  \label{eq:mode}
\end{equation}
Here the kick comes from a fresh batch and is independent of the current
displacement. The variances of the two terms in \eqref{eq:mode} therefore
add. If the variance has settled to a stationary value $s_k$, it satisfies
\[
  s_k=(1-\eta\lambda_k)^2s_k+\eta^2\frac{\sigma^2}{B}\lambda_k .
\]
Solving gives
\begin{equation}
  s_k
  =\frac{\eta^2(\sigma^2/B)\lambda_k}{1-(1-\eta\lambda_k)^2}
  =\frac{\eta\sigma^2/B}{2-\eta\lambda_k},
  \label{eq:stationary}
\end{equation}
provided $0<\eta\lambda_k<2$, so that $|1-\eta\lambda_k|<1$ and the
mode is stable in this fixed-covariance approximation. All modes are
stable if $0<\eta<2/\lambda_{\max}$, where $\lambda_{\max}$ is the
largest Hessian eigenvalue. For the full SGD dynamics, a finite stationary
variance can require a smaller step size because the mini-batch Hessian
fluctuates.

Now consider the small-step regime $\eta\lambda_k\ll 1$.
Then \eqref{eq:stationary} simplifies to
\begin{equation}
  s_k\approx\frac{\eta\sigma^2}{2B},
  \label{eq:stationary-small-eta}
\end{equation}
which is (to leading order) independent of $\lambda_k$.
This is the punchline of the toy model: even though the step noise is
larger in sharp directions, those same directions are also more strongly
contracted by the drift, and for small $\eta$ these effects cancel to
leading order. In the Hessian eigenbasis, the stationary fluctuations
of the iterate can therefore look approximately isotropic.

\begin{figure}[!t]
  \centering
  \resizebox{\linewidth}{!}{\input{sgd_fluctuations.tex}}
  \caption{One-step kicks and stationary fluctuations on the same quadratic
  loss. The gray contours show a loss with Hessian eigenvalues $1$ and $9$
  along the soft and stiff modes, respectively. Each covariance ellipse
  is scaled to the same total variance to compare its shape.
  \textbf{(a)} In the linear-regression toy model, a single SGD kick has
  larger variance along the stiff mode.
  \textbf{(b)} In the local approximation that freezes the gradient-noise
  covariance, stronger contraction along the stiff mode nearly balances
  the larger kicks at $\eta=0.01$, giving a nearly circular stationary ellipse.
  \textbf{(c)} With isotropic noise in overdamped Langevin dynamics, the
  stationary variance is inversely proportional to curvature, so the
  ellipse is elongated along the soft mode.}
  \label{fig:fluctuations}
\end{figure}
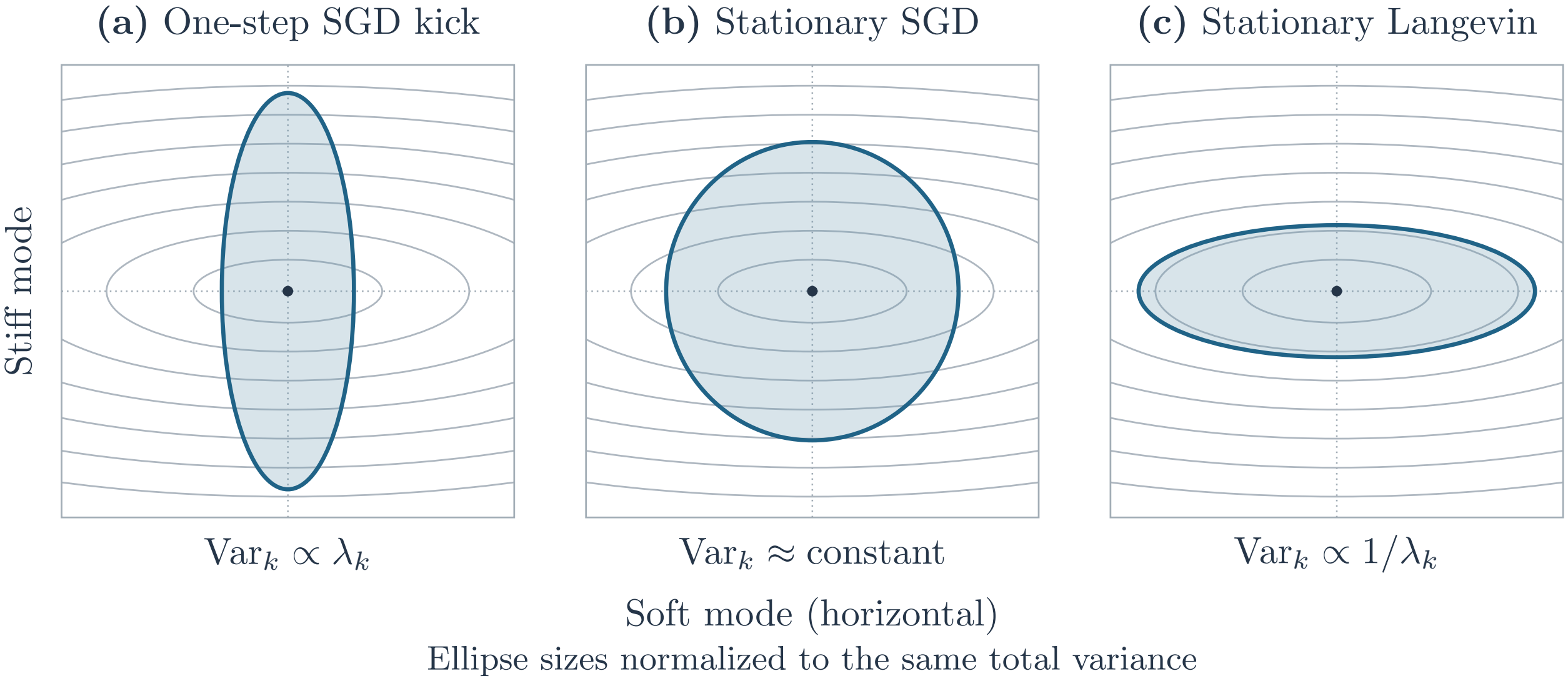

Panels (a) and (b) of Figure~\ref{fig:fluctuations} show how larger kicks
in the stiff direction can still produce nearly isotropic stationary
fluctuations at small step size.

\section{SGD vs.\ Langevin dynamics}

It is useful to contrast the toy SGD calculation with the ``thermal'' picture of an overdamped particle with drift set by curvature, and with \emph{isotropic} overdamped Langevin (Ornstein--Uhlenbeck) kicks set by a temperature:
\[
  d\bm{\delta}_t=-\mathbf H\bm{\delta}_t\,dt+\sqrt{2T}\,d\bm W_t,
  \qquad
  \operatorname{Cov}(d\bm W_t)=\mathbf I\,dt,
\]
where $T$ is the temperature in energy units and $\bm W_t$ is standard
$d$-dimensional Brownian motion.
The stationary covariance is proportional to the inverse Hessian.
For each mode one finds
\[
  \operatorname{Var}(\delta^{(k)})=\frac{T}{\lambda_k}.
\]
Flatter directions fluctuate more.

In our SGD toy model, by contrast, the local noise covariance is not
isotropic: near $\bm{\theta}_*$ it scales approximately like $\mathbf H$,
see \eqref{eq:kick}.
That single change results in a different outcome.
Isotropic noise plus anisotropic curvature yields anisotropic variance
($\propto\mathbf H^{-1}$), while curvature-scaled noise yields an approximate
cancellation and hence an approximately mode-independent variance
\eqref{eq:stationary-small-eta}.
This is why it can be misleading to jump straight from ``SGD is noisy'' to
``SGD is Langevin'' without first inspecting what the SGD noise covariance
actually looks like.
Panel (c) of Figure~\ref{fig:fluctuations} shows the Langevin fluctuations
elongated along the soft direction.

As we increase $\eta$, the cancellation is no longer as effective in the
stiff directions. In the fixed-covariance approximation,
\eqref{eq:stationary} shows that the fluctuations across a narrow ravine
grow as $\eta\lambda_k$ approaches $2$ from below.
The stationary covariance of the parameters can be calculated more
precisely~\cite{LiuEtAl2021,ZiyinEtAl2022}, but the main effect is already
apparent in this approximation.
This local calculation predicts larger excursions, which may lead to
escape from a narrow valley if the landscape has a finite barrier.

\section{From the toy model to practice}

\begin{figure}[!b]
  \centering
  \includegraphics[width=0.78\linewidth]{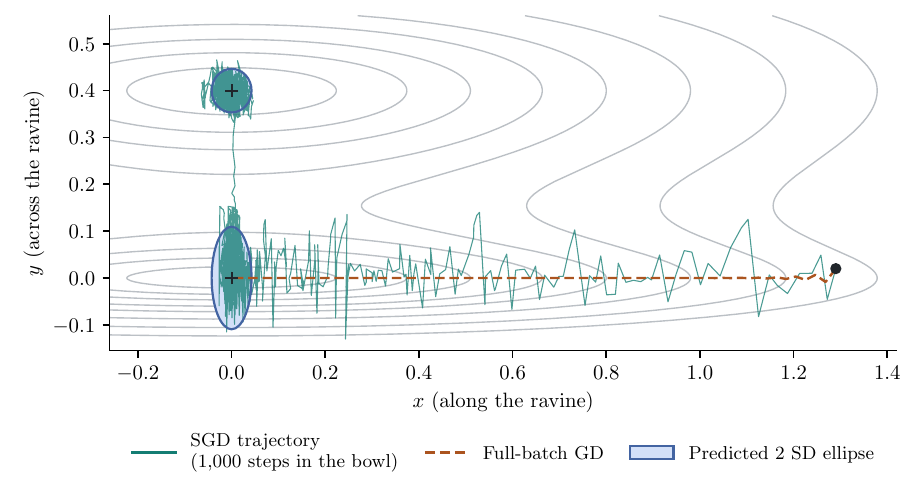}
  \caption{SGD crosses a saddle out of a narrow ravine and remains in
  a broader bowl for the rest of the run. At the same step size,
  $\eta=0.017$, full-batch gradient descent stays in the ravine.
  Both trajectories start at the dot, $(1.29,0.02)$.
  The SGD trajectory uses \eqref{eq:two-basin-update} with $B=4$ and
  $\sigma=0.46$. It crosses to the bowl side of the saddle at step 660
  and is shown through step 1671, 1,000 steps after it first reaches $y>0.34$.
  The shaded ellipses extend two predicted standard deviations along each
  principal axis, using the local curvature in \eqref{eq:stationary}.}
  \label{fig:escape}
\end{figure}

The linear-regression calculation above is only a toy model, but the
mechanism behind it is broader than least squares. Near a minimum,
curvature controls how strongly gradient descent pulls the iterate
back, and the gradient-noise covariance controls the size of the kicks
in different directions.
With finite step size, SGD explores the landscape, and different
basins can have different \emph{stochastic stability}. To see what the
fluctuations can do in a landscape with two minima, consider the loss
\begin{equation}
  \mathcal L(x,y)=\tfrac12\bigl[x^2+f(y)^2\bigr],
  \qquad
  f(y)=\frac{5y(y-0.4)}{\sqrt{y^2+0.2^2}} .
  \label{eq:landscape}
\end{equation}
Here $x$ and $y$ are the two parameters. Both minima have zero loss,
at $(0,0)$ in the ravine and $(0,0.4)$ in the bowl. The curvature in
$x$ is $1$ at both minima. In $y$ the curvature is
$\partial^2\mathcal L/\partial y^2=f'(y)^2+f(y)f''(y)$, which reduces
to $f'(y)^2$ at either minimum because $f(y)=0$ there.
This gives curvatures $100$ in the ravine and
$20$ in the bowl. The saddle between them is at $x=0$ and
$y\simeq0.154$, where $f'(y)=0$.

To define SGD for this landscape, take the loss on one example to be
$\tfrac12[(x-a)^2+(f(y)-b)^2]$. The targets $a$ and $b$ are independent
zero-mean Gaussian draws with variance $\sigma^2$. Averaging this loss
over the targets gives \eqref{eq:landscape} plus the constant $\sigma^2$,
which does not affect any gradient. For a batch of $B$ examples, the
target averages $\bar a_t$ and $\bar b_t$ are independent Gaussians of
variance $\sigma^2/B$. The updates at each step are therefore
\begin{equation}
  x_{t+1}=x_t-\eta(x_t-\bar a_t),\qquad
  y_{t+1}=y_t-\eta\bigl[f(y_t)-\bar b_t\bigr]f'(y_t).
  \label{eq:two-basin-update}
\end{equation}
Setting both target averages to zero gives gradient descent on
\eqref{eq:landscape}, labeled full-batch GD in the figure. In the
$y$ direction the noise variance of the
gradient is $\sigma^2 f'(y)^2/B$, so the covariance at each minimum
again has the form in \eqref{eq:kick}.

In Figure~\ref{fig:escape}, we show how SGD escapes the narrow ravine
and stays in the broader bowl for the rest of the run, even though
the two minima have the same loss. At the same step size, $\eta=0.017$,
gradient descent from the same point stays in the ravine. Both minima
are locally stable under gradient descent: $\eta\lambda_y=1.70$ in
the ravine and $0.34$ in the bowl. The local variance near the minimum,
estimated from \eqref{eq:stationary}, gives a scale for the fluctuations
at the bottom of the ravine. The predicted standard deviations in $y$
are about $0.055$ in the ravine and $0.023$ in the bowl.

To predict how often a fluctuation carries SGD across the saddle, we
would also need to know how the loss and the noise change along the
way, which is a harder problem than we have solved.

\section*{Acknowledgments}

I thank the students in my Physics and AI class for enduring it.
I used OpenAI Codex to assist with drafting and editing the manuscript,
checking calculations and references, and preparing the figures.

\bibliographystyle{unsrtnat}
\bibliography{references}
\end{document}

%% file: sgd_fluctuations.tex
\begingroup
\definecolor{chSevenInk}{HTML}{253548}
\definecolor{chSevenBlue}{HTML}{206387}
\definecolor{chSevenGray}{HTML}{83919E}
\begin{tikzpicture}[
    x=1.35cm, y=1.35cm,
    every node/.style={text=chSevenInk,font=\small,inner sep=2pt},
    guide axis/.style={chSevenGray!75,line width=.42pt,densely dotted},
    frame/.style={chSevenGray!75,line width=.45pt}
  ]
  \pgfmathsetmacro{\softCurvature}{1}
  \pgfmathsetmacro{\stiffCurvature}{9}
  \pgfmathsetmacro{\stepSize}{.01}
  \pgfmathsetmacro{\contourRatio}{sqrt(\softCurvature/\stiffCurvature)}
  \pgfmathsetmacro{\kickSoft}{\softCurvature/(\softCurvature+\stiffCurvature)}
  \pgfmathsetmacro{\kickStiff}{1-\kickSoft}
  \pgfmathsetmacro{\stationarySoft}{(2-\stepSize*\stiffCurvature)/(4-\stepSize*(\softCurvature+\stiffCurvature))}
  \pgfmathsetmacro{\stationaryStiff}{1-\stationarySoft}
  \foreach \shift/\letter/\panelTitle/\softVariance/\stiffVariance/\relation in {
    0/a/One-step SGD kick/\kickSoft/\kickStiff/{\operatorname{Var}_k\propto\lambda_k},
    4.88/b/Stationary SGD/\stationarySoft/\stationaryStiff/{\operatorname{Var}_k\approx\text{constant}},
    9.76/c/Stationary Langevin/\kickStiff/\kickSoft/{\operatorname{Var}_k\propto 1/\lambda_k}}{
    \begin{scope}[xshift=\shift cm]
      \node at (0,1.84) {\textbf{(\letter)} \panelTitle};
      \begin{scope}
        \clip (-1.56,-1.56) rectangle (1.56,1.56);
        \draw[guide axis] (-1.56,0)--(1.56,0) (0,-1.56)--(0,1.56);
        \foreach \radius in {.65,1.25,1.85,2.45,3.05,3.65,4.25}{
          \pgfmathsetmacro{\shortRadius}{\radius*\contourRatio}
          \draw[chSevenGray!65,line width=.46pt] (0,0) ellipse [x radius=\radius,y radius=\shortRadius];
        }
        \pgfmathsetmacro{\radx}{1.44*sqrt(\softVariance)}
        \pgfmathsetmacro{\rady}{1.44*sqrt(\stiffVariance)}
        \filldraw[draw=chSevenBlue,fill=chSevenBlue!65,fill opacity=.27,line width=1.1pt]
          (0,0) ellipse [x radius=\radx,y radius=\rady];
        \fill[chSevenInk] (0,0) circle[radius=1.4pt];
      \end{scope}
      \draw[frame] (-1.56,-1.56) rectangle (1.56,1.56);
      \node at (0,-1.81) {$\relation$};
    \end{scope}
  }
  \node[rotate=90] at (-1.86,0) {Stiff mode};
  \node at (3.615,-2.24) {Soft mode (horizontal)};
  \node[font=\footnotesize] at (3.615,-2.55) {Ellipse sizes normalized to the same total variance};
\end{tikzpicture}%
\endgroup

%% file: sgd_flat_minima.bbl
\begin{thebibliography}{7}
\providecommand{\natexlab}[1]{#1}
\providecommand{\url}[1]{\texttt{#1}}
\expandafter\ifx\csname urlstyle\endcsname\relax
  \providecommand{\doi}[1]{doi: #1}\else
  \providecommand{\doi}{doi: \begingroup \urlstyle{rm}\Url}\fi

\bibitem[Yang et~al.(2023)Yang, Tang, and Tu]{YangTangTu2023}
Ning Yang, Chao Tang, and Yuhai Tu.
\newblock Stochastic gradient descent introduces an effective
  landscape-dependent regularization favoring flat solutions.
\newblock \emph{Physical Review Letters}, 130\penalty0 (23):\penalty0 237101,
  2023.
\newblock \doi{10.1103/PhysRevLett.130.237101}.

\bibitem[Wei and Schwab(2019)]{WeiSchwab2019}
Mingwei Wei and David~J. Schwab.
\newblock How noise affects the {Hessian} spectrum in overparameterized neural
  networks, 2019.
\newblock URL \url{https://arxiv.org/abs/1910.00195}.
\newblock arXiv:1910.00195.

\bibitem[Zhang et~al.(2018)Zhang, Liao, Rakhlin, Miranda, Golowich, and
  Poggio]{ZhangEtAl2018}
Chiyuan Zhang, Qianli Liao, Alexander Rakhlin, Brando Miranda, Noah Golowich,
  and Tomaso Poggio.
\newblock Theory of deep learning {IIb}: Optimization properties of {SGD},
  2018.
\newblock URL \url{https://arxiv.org/abs/1801.02254}.
\newblock arXiv:1801.02254.

\bibitem[Zhu et~al.(2019)Zhu, Wu, Yu, Wu, and Ma]{ZhuEtAl2019}
Zhanxing Zhu, Jingfeng Wu, Bing Yu, Lei Wu, and Jinwen Ma.
\newblock The anisotropic noise in stochastic gradient descent: Its behavior of
  escaping from sharp minima and regularization effects.
\newblock In \emph{Proceedings of the 36th International Conference on Machine
  Learning}, volume~97 of \emph{Proceedings of Machine Learning Research},
  pages 7654--7663. PMLR, 2019.
\newblock URL \url{https://proceedings.mlr.press/v97/zhu19e.html}.

\bibitem[Keskar et~al.(2017)Keskar, Mudigere, Nocedal, Smelyanskiy, and
  Tang]{KeskarEtAl2017}
Nitish~Shirish Keskar, Dheevatsa Mudigere, Jorge Nocedal, Mikhail Smelyanskiy,
  and Ping Tak~Peter Tang.
\newblock On large-batch training for deep learning: Generalization gap and
  sharp minima.
\newblock In \emph{Proceedings of the 5th International Conference on Learning
  Representations}, 2017.
\newblock URL \url{https://arxiv.org/abs/1609.04836}.

\bibitem[Liu et~al.(2021)Liu, Ziyin, and Ueda]{LiuEtAl2021}
Kangqiao Liu, Liu Ziyin, and Masahito Ueda.
\newblock Noise and fluctuation of finite learning rate stochastic gradient
  descent.
\newblock In \emph{Proceedings of the 38th International Conference on Machine
  Learning}, volume 139 of \emph{Proceedings of Machine Learning Research},
  pages 7045--7056. PMLR, 2021.
\newblock URL \url{https://proceedings.mlr.press/v139/liu21ad.html}.

\bibitem[Ziyin et~al.(2022)Ziyin, Liu, Mori, and Ueda]{ZiyinEtAl2022}
Liu Ziyin, Kangqiao Liu, Takashi Mori, and Masahito Ueda.
\newblock Strength of minibatch noise in {SGD}.
\newblock In \emph{Proceedings of the 10th International Conference on Learning
  Representations}, 2022.
\newblock URL \url{https://arxiv.org/abs/2102.05375}.

\end{thebibliography}
